\documentclass[conference]{IEEEtran}
\IEEEoverridecommandlockouts
\usepackage{cite}
\usepackage{amsmath,amssymb,amsfonts}
\usepackage{algorithmic}
\usepackage{graphicx}
\usepackage{textcomp}
\usepackage{xcolor}
\usepackage{booktabs}
\usepackage{etoolbox}
\makeatletter
\patchcmd{\@makecaption}{\addvspace{0.5\baselineskip}}{\addvspace{3pt}}{}{}
\def\@IEEEtablecaptionsepspace{\vskip 2pt\relax}%
\makeatother
\usepackage{multirow}
\usepackage{url}
\usepackage[hidelinks]{hyperref}
\usepackage{flushend}
\usepackage{float}
\usepackage{CJKutf8}

\def\BibTeX{{\rm B\kern-.05em{\sc i\kern-.025em b}\kern-.08em
    T\kern-.1667em\lower.7ex\hbox{E}\kern-.125emX}}

\begin{document}

\title{MuseGran: Multi-Granularity Conditioning with Music-Aware Position Encoding for Long-Form Music Generation}

\author{%
\begin{tabular}[t]{@{}c@{\enspace}c@{\enspace}c@{\enspace}c@{\enspace}c@{}}
\begin{tabular}[t]{@{}c@{}}1\textsuperscript{st} Chenyu Liu\thanks{\textsuperscript{\dag}Corresponding author: ligang5@xiaomi.com}\\{\footnotesize\itshape MiLM Plus, Xiaomi Inc.}\\{\footnotesize China}\end{tabular} &
\begin{tabular}[t]{@{}c@{}}2\textsuperscript{nd} Zerui Han\\{\footnotesize\itshape MiLM Plus, Xiaomi Inc.}\\{\footnotesize China}\end{tabular} &
\begin{tabular}[t]{@{}c@{}}3\textsuperscript{rd} Gang Li\textsuperscript{\dag}\\{\footnotesize\itshape MiLM Plus, Xiaomi Inc.}\\{\footnotesize China}\end{tabular} &
\begin{tabular}[t]{@{}c@{}}4\textsuperscript{th} Yifan Liao\\
{\footnotesize\itshape NERCMS, School of Computer Science,}\\[-0.3ex]{\footnotesize\itshape Wuhan University}\\{\footnotesize\itshape MiLM Plus, Xiaomi Inc.}\\{\footnotesize China}\end{tabular} &
\begin{tabular}[t]{@{}c@{}}5\textsuperscript{th} Yadong Niu\\{\footnotesize\itshape MiLM Plus, Xiaomi Inc.}\\{\footnotesize China}\end{tabular}
\end{tabular}%
\\[0.6em]
\begin{tabular}[t]{@{}c@{\quad}c@{\quad}c@{\quad}c@{\quad}c@{}}
\begin{tabular}[t]{@{}c@{}}6\textsuperscript{th} Xingwei Sun\\{\footnotesize\itshape MiLM Plus, Xiaomi Inc.}\\{\footnotesize China}\end{tabular} &
\begin{tabular}[t]{@{}c@{}}7\textsuperscript{th} Jiahao Mei\\{\footnotesize\itshape MiLM Plus, Xiaomi Inc.}\\{\footnotesize China}\end{tabular} &
\begin{tabular}[t]{@{}c@{}}8\textsuperscript{th} Jiahao Zhou\\{\footnotesize\itshape MiLM Plus, Xiaomi Inc.}\\{\footnotesize China}\end{tabular} &
\begin{tabular}[t]{@{}c@{}}9\textsuperscript{th} Heinrich Dinkel\\{\footnotesize\itshape MiLM Plus, Xiaomi Inc.}\\{\footnotesize China}\end{tabular} &
\begin{tabular}[t]{@{}c@{}}10\textsuperscript{th} Jian Luan\\{\footnotesize\itshape MiLM Plus, Xiaomi Inc.}\\{\footnotesize China}\end{tabular}
\end{tabular}%
\vspace{-6pt}
}




\maketitle

\begin{abstract}
Controllable music generation has progressed beyond global text conditioning toward fine-grained temporal control, yet unified multi-granularity control remains underexplored for long-form instrumental music.
We present MuseGran, a latent diffusion Transformer that generates up to 180\,s of 44.1\,kHz stereo instrumental music. To make the structured control interface accessible from free-form prompts, a StructPlanner module maps natural language requests, including colloquial phrasing, to structured musical specifications.
The generation framework combines three components:
(1)~A conditioning architecture that injects heterogeneous global, segment-level, and frame-level controls through granularity-matched pathways.
(2)~MusicRoPE, a hierarchical rotary position embedding that separately encodes bar, beat, and sequence positions and adds a periodic bar prior for phrase-level recurrence.
(3)~SegAlign, a segment-level representation alignment strategy that regularizes musicality while preserving condition semantics.
Experiments on Song Describer show that explicit beat/key conditioning accounts for the primary SongEval Coherence gain (2.971 to 3.327) over the fine-tuned Stable Audio Open baseline, while MusicRoPE adds a further increment (to 3.407) and improves rhythmic naturalness in subjective evaluation; segment conditioning improves controllability (RMS$_\rho$: 0.333 to 0.711) with limited perceptual degradation. Demo page, source code, and model weights are available at \url{https://github.com/xiaomi-research/musegran}.
\end{abstract}


\section{Introduction}

Text-to-music generation has progressed from global text-conditioned synthesis~\cite{DBLP:conf/nips/CopetKGRKSAD23,DBLP:conf/icassp/EvansPCZTP25} toward fine-grained temporal control. Existing systems inject frame-level signals such as beats, melodies, or dynamics~\cite{novack2026low,DBLP:conf/icml/TsaiWLYCCY25,DBLP:journals/taslp/WuDWB24,DBLP:conf/icassp/HouLYXSZZ25}, while segment-level methods mainly target short background-music clips~\cite{yang2025tvcmusicgen} or vocal song generation~\cite{DBLP:journals/corr/abs-2510-18416}. For long-form instrumental music, these levels are complementary: global attributes define intent, segment descriptions specify arrangement, and frame-level signals maintain rhythmic precision. Finer control also creates an input-specification mismatch: users may describe high-level intent such as style, mood, or instrumentation through brief natural language prompts with colloquial phrasing, whereas controllable generators require structured attributes such as key, tempo, section layout, and dynamics. Unified multi-granularity control across these levels remains underexplored for long-form instrumental generation.

We propose MuseGran, a multi-granularity conditioning framework that realizes structured musical specifications at three levels---global attributes (text, key, duration), segment-level structure (per-segment text and target RMS energy), and frame-level temporal signals (beat/downbeat positions)---within a latent diffusion architecture generating up to $\sim$180\,s of 44.1\,kHz stereo instrumental music. A StructPlanner module maps free-form natural language prompts to this structured interface (Sec.~\ref{sec:structplanner}).

\begin{figure*}[t]
\centering
\includegraphics[width=0.97\textwidth]{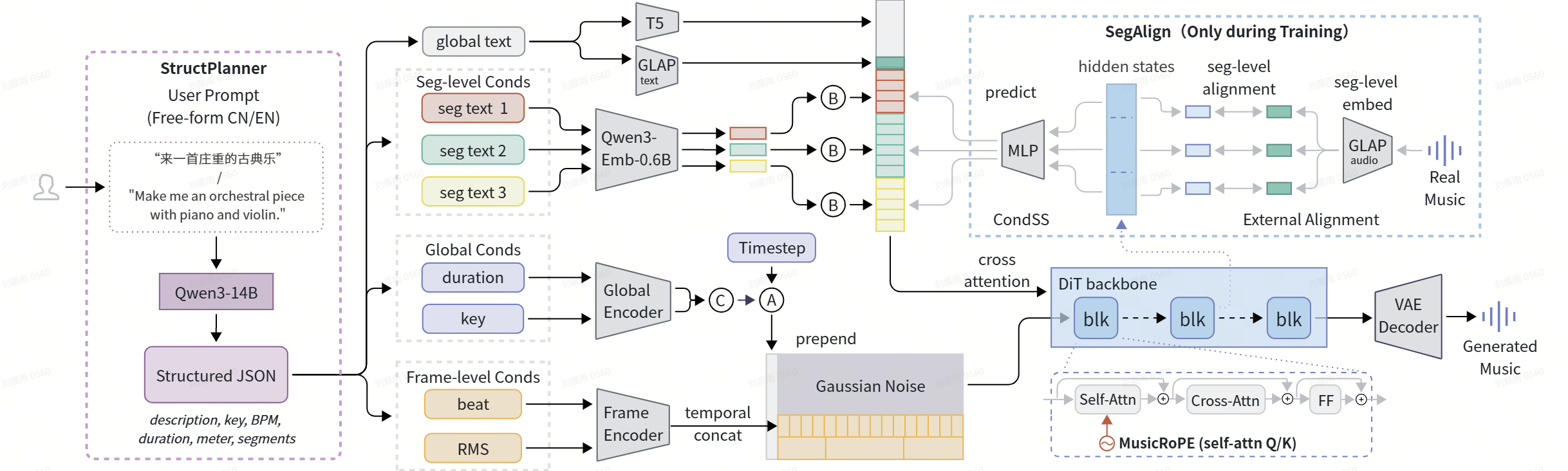}
\vspace{-8pt}
\caption{MuseGran framework. Global text and broadcast segment text via cross-attention, key/duration via prepending, and RMS/beat/downbeat via channel concatenation. MusicRoPE modifies Q/K geometry; SegAlign (training only) supervises intermediate representations via EA and CondSS.}
\label{fig:framework}
\end{figure*}

This introduces two technical challenges. First, music exhibits rich periodic temporal structure at multiple scales (beat, bar, phrase), yet standard position embeddings represent only a single linear position axis. We propose MusicRoPE, a hierarchical rotary position embedding that partitions the $d/2{=}32$ rotation pairs into bar, beat, and sequence groups (8:8:16) with differentiated frequency bases and a periodic bar prior. This provides a metrical inductive bias for self-attention without adding attention branches.

Second, jointly injecting dense segment-level and frame-level controls can degrade musical coherence. We propose SegAlign, a segment-level representation supervision mechanism that aligns intermediate hidden states with a frozen audio encoder while reconstructing per-segment condition embeddings, improving musical coherence while keeping generated segments consistent with their input descriptions.

Our main contributions are:
\begin{enumerate}
    \item A \textbf{multi-granularity conditioning architecture} with separate injection pathways for global, segment-level, and frame-level controls within a unified DiT backbone.
    \item \textbf{MusicRoPE}, a hierarchical rotary position embedding encoding bar, beat, and sequence positions with differentiated frequency bases and a periodic bar prior, providing musically grounded positional inductive bias.
    \item \textbf{SegAlign}, a segment-level representation alignment strategy combining external alignment and condition self-supervision to improve coherence while keeping segment representations aligned with input conditions.
\end{enumerate}
StructPlanner bridges free-form requests and the structured interface, enabling natural-language access.

\section{Related Work}

\subsection{Long-Form Music Generation}

Autoregressive models~\cite{DBLP:conf/nips/CopetKGRKSAD23,DBLP:journals/corr/abs-2301-11325} generate music from global text via neural audio codecs~\cite{defossezhigh}, with high fidelity but sequential decoding. Latent diffusion~\cite{ho2020denoising,songscore,rombach2022high} enables parallel generation, with AudioLDM~\cite{liu2023audioldm}, Noise2Music~\cite{DBLP:journals/corr/abs-2302-03917}, and AudioLDM~2~\cite{DBLP:journals/taslp/LiuYLMKTWWWP24} extending text-conditioned audio generation. Later systems extend duration~\cite{schneider2024mousai}: Stable Audio Open~\cite{DBLP:conf/icassp/EvansPCZTP25} generates up to 47\,s, its long-form extension~\cite{DBLP:conf/ismir/EvansPCZTP24} scales to $\sim$285\,s, and MeLoDy~\cite{DBLP:conf/nips/LamT0YFTJXMSCW023} combines language-model and diffusion components. Recent systems---FluxMusic~\cite{fei2024fluxmusic}, InspireMusic~\cite{lu2025inspiremusic}, Seed-Music~\cite{bai2024seed}, ACE-Step~\cite{DBLP:journals/corr/abs-2506-00045} and ACE-Step~1.5~\cite{DBLP:journals/corr/abs-2602-00744}---improve duration, quality, and prompting, while unified multi-granularity control for long-form instrumental generation remains underexplored.

\subsection{Temporal and Structural Control}

Controllable generation has been studied through several interfaces. Mustango~\cite{DBLP:conf/naacl/MelechovskyGGMH24}, Music ControlNet~\cite{DBLP:journals/taslp/WuDWB24}, MusiConGen~\cite{DBLP:conf/ismir/LanHCY24}, and JASCO~\cite{DBLP:conf/ismir/TalZGKA24} introduce controls such as beat, chord, melody, rhythm, dynamics, drums, or audio prompts. Complementary methods include Stable Audio ControlNet~\cite{DBLP:conf/icassp/HouLYXSZZ25} for melody-and-text editing, DITTO~\cite{DBLP:conf/icml/NovackMBB24} for inference-time latent optimization, LatCH~\cite{novack2026low} for lower guidance cost, and MuseControlLite~\cite{DBLP:conf/icml/TsaiWLYCCY25}, Jen-1~\cite{li2024jen}, and MG2~\cite{wei2024melody} for adapter/task-specific control. Segment-level text control has also emerged: TVC-MusicGen~\cite{yang2025tvcmusicgen} uses temporal boundaries and local descriptions for 30\,s background music generation, while SegTune~\cite{DBLP:journals/corr/abs-2510-18416} broadcasts segment prompts for vocal song generation with lyric-duration prediction. In contrast, our focus is unified global-, segment-, and frame-level control for long-form instrumental generation.

\subsection{Positional Encoding for Music}

Music Transformer~\cite{huangmusic} showed that relative attention improves long-term structure in symbolic music. RoPE~\cite{DBLP:journals/ijon/SuALPBL24} has been adopted in recent music systems~\cite{DBLP:conf/icml/TsaiWLYCCY25,novack2026low}, typically using a fixed-base latent frame index. NLP positional methods (ALiBi~\cite{DBLP:conf/iclr/PressSL22}, YaRN~\cite{DBLP:conf/iclr/PengQFS24}) modify positional injection or extrapolation, but still operate on a single token-position axis. We instead encode bar, beat, and frame indices jointly within rotary attention to reflect music's metrical hierarchy.

\subsection{Representation Alignment}

REPA~\cite{DBLP:conf/iclr/YuKJJHSX25} improves generation by aligning intermediate diffusion representations with pretrained encoders. ACE-Step~\cite{DBLP:journals/corr/abs-2506-00045} applies REPA-style alignment with MERT and m-HuBERT representations over fixed temporal windows. However, fixed windows do not necessarily correspond to musical boundaries, and external alignment alone does not guarantee that condition semantics are preserved.

\section{Method}

We address the task of conditional music generation $\mathbf{x} \sim p(\mathbf{x} \mid \mathcal{C})$, where $\mathcal{C} = \{\mathbf{c}^g, \{\mathbf{c}^s_k\}_{k=1}^K, \mathbf{c}^f\}$ comprises global attributes $\mathbf{c}^g$ (text, key, duration), $K$ segment-level descriptors $\mathbf{c}^s_k$ (per-segment text and target RMS energy), and frame-level temporal signals $\mathbf{c}^f$ (beat/downbeat positions). MuseGran instantiates this formulation as a latent diffusion Transformer~\cite{DBLP:conf/iccv/PeeblesX23,DBLP:conf/icassp/EvansPCZTP25} with three components (Fig.~\ref{fig:framework}): a multi-granularity conditioning system, MusicRoPE, and SegAlign.

\subsection{Multi-Granularity Conditioning}

Each condition uses a pathway matched to its representation: semantic conditions are injected through attention, dense temporal signals are aligned frame by frame, and discrete attributes are shared across all positions.

\textbf{Global.} Text prompts are encoded by T5-base~\cite{DBLP:journals/jmlr/RaffelSRLNMZLL20} into 128 token embeddings and by GLAP~\cite{dinkel2026glap} (an audio-language contrastive model) into a pooled embedding; these are concatenated along the sequence dimension and injected via cross-attention, combining T5's linguistic expressiveness with GLAP's audio-aligned semantic space (Table~\ref{tab:cond_ablation}). Musical key and duration are prepended as learned embeddings.

\textbf{Segment-Level.} Per-segment text descriptions (style, instrumentation, rhythm) are encoded by a frozen Qwen3-Embedding-0.6B~\cite{DBLP:journals/corr/abs-2505-09388} encoder into one 1024-dimensional embedding per segment. Each embedding is broadcast over a 64$\times$ downsampled latent time axis according to timestamp boundaries, producing $\sim$60 conditioning tokens for 180\,s generation. The full-resolution latent attends to this segment representation via cross-attention, which empirically performs better than channel concatenation (Sec.~\ref{sec:ablation}).

\textbf{Frame-Level.} Beat and downbeat positions are encoded following MusiConGen~\cite{DBLP:conf/ismir/LanHCY24} as soft-kernel-smoothed frame-wise signals. At inference, beat/downbeat signals can be user-provided or synthesized from the specified BPM and meter. Segment-level RMS targets are discretized into bins, broadcast to frames, and concatenated channel-wise with the noisy latent together with beat/downbeat signals.

Each condition is independently dropped ($p{=}0.3$) during training for classifier-free guidance~\cite{DBLP:journals/corr/abs-2207-12598} at inference.

\subsection{MusicRoPE}

\begin{figure}[t]
\centering
\includegraphics[width=0.9\columnwidth,trim=0 20pt 0 0,clip]{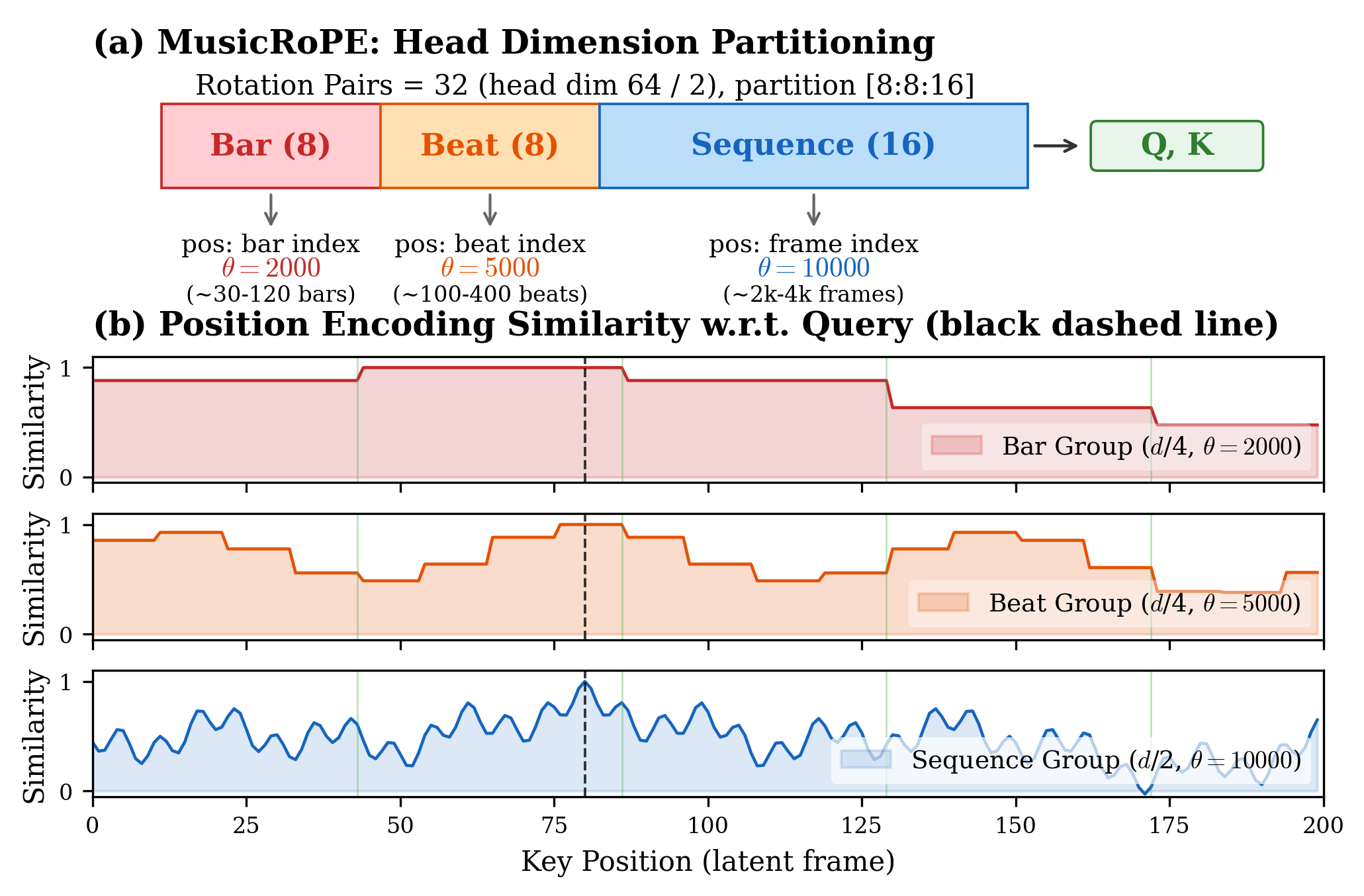}
\vspace{-6pt}
\caption{MusicRoPE. \textbf{(a)}~Bar/Beat/Sequence rotation groups (8/8/16) with bases $\theta{=}2000/5000/10000$. \textbf{(b)}~Per-group cosine similarity w.r.t.\ a fixed query: within-bar plateaus, beat-level progression, monotonic distance decay.}
\label{fig:musicrope}
\end{figure}

Standard RoPE~\cite{DBLP:journals/ijon/SuALPBL24} encodes a linear position index without leveraging music's multi-level temporal hierarchy. MusicRoPE partitions the $d/2{=}32$ rotation pairs (head dimension $d{=}64$) into three groups---Bar (8), Beat (8), and Sequence (16)---each with a meaningful position index and calibrated base frequency (Fig.~\ref{fig:musicrope}a). It modifies Q/K geometry, requiring no auxiliary attention branches and only a lightweight bar-phase prior. For frame $t$:
\begin{align}
    \text{MusicRoPE}(\mathbf{x}, t) = [ & R(b(t), \theta_{\text{bar}})\,\mathbf{x}_{\text{bar}} \,\|\, R(\beta(t), \theta_{\text{beat}})\,\mathbf{x}_{\text{beat}} \notag\\
    & \|\, R(t, \theta_{\text{seq}})\,\mathbf{x}_{\text{seq}} ]
\end{align}
where $b(t)$ denotes the bar index and $\beta(t)$ denotes the cumulative beat index, both derived from beat/downbeat annotations; $R(m, \theta)$ denotes standard RoPE rotation with base $\theta$, and $\|$ denotes concatenation. The resulting attention geometry reflects musical proximity: frames in the same bar share similar bar-group rotations, adjacent beats receive beat-level ordering, and nearby frames maintain local coherence through the sequence group (Fig.~\ref{fig:musicrope}b).

\textbf{Base Frequency Design.} The choice $\theta_{\text{bar}}{<}\theta_{\text{beat}}{<}\theta_{\text{seq}}$ reflects the inverse relationship between position index range and required angular resolution. In our training set (213K tracks, median 162\,s, median BPM 120), bar indices span 26--118 ($\theta_{\text{bar}}{=}2000$); beat indices span 97--403 ($\theta_{\text{beat}}{=}5000$); latent frames span 1.4K--3.9K ($\theta_{\text{seq}}{=}10000$, the standard default). The sequence group (16 of 32 pairs) preserves standard RoPE behavior, maintaining local distance-based modeling.

\textbf{Periodic Bar Prior.} A learned embedding $\mathbf{e}_{b(t) \bmod P}$, with the same dimensionality as the full rotated Q/K representation, is indexed by bar phase and added after MusicRoPE is applied, encouraging same-phase positions within a phrase cycle to share structural affinity. Note that the bar index $b(t)$ (i.e., the bar position) tracks absolute bar progression, whereas the bar phase $b(t) \bmod P$ encodes the recurring position within the phrase cycle. Training statistics show a median segment length of 8 bars, with 90\% of segments spanning 4--16 bars; $P{=}8$ is adopted as default (ablated in Sec.~\ref{sec:ablation}).

\begin{table*}[!t]
\centering
\scriptsize
\setlength{\abovecaptionskip}{2pt}
\setlength{\belowcaptionskip}{-2pt}
\caption{Overall comparison. Controls mark each model's extra conditions beyond text (all models are text-conditioned); Seg.: segment text and RMS. Qo excludes segment conditioning and SegAlign; Co includes both. Baselines limited to 47\,s run at native duration. $^*$No public checkpoint; metrics from original paper.}
\label{tab:overall}
\setlength{\tabcolsep}{2.5pt}
\renewcommand{\arraystretch}{0.80}
\begin{tabular}{@{}l c@{\hspace{2.5pt}}c@{\hspace{2.5pt}}c@{\hspace{2.5pt}}c@{\hspace{2.5pt}}c c cccc cccc cc cc c@{}}
\toprule
\multirow{2}{*}{Model} & \multicolumn{5}{c}{\textbf{Controls}} & \multirow{2}{*}{Dur.} & \multicolumn{4}{c}{\textbf{Perceptual}} & \multicolumn{4}{c}{\textbf{Aesthetic}} & \multicolumn{2}{c}{\textbf{Distributional}} & \multicolumn{2}{c}{\textbf{Text-Audio}} & \textbf{Control} \\
\cmidrule(lr){2-6} \cmidrule(lr){8-11} \cmidrule(lr){12-15} \cmidrule(lr){16-17} \cmidrule(lr){18-19} \cmidrule(lr){20-20}
 & Beat & Key & Chord & Mel. & Seg. & & Coh$\uparrow$ & Mus$\uparrow$ & Mem$\uparrow$ & Cla$\uparrow$ & CE$\uparrow$ & CU$\uparrow$ & PC$\uparrow$ & PQ$\uparrow$ & FAD$\downarrow$ & KL$\downarrow$ & CLAP$\uparrow$ & MuLan$\uparrow$ & BF1$\uparrow$ \\
\midrule
Stable Audio Open (SAO)~\cite{DBLP:conf/icassp/EvansPCZTP25} & & & & & & 47\,s & 2.573 & 2.396 & 2.303 & 2.243 & 7.021 & 7.868 & 4.146 & 8.019 & 106.14 & 0.648 & \textbf{0.408} & 0.227 & 0.276 \\
MusicGen~\cite{DBLP:conf/nips/CopetKGRKSAD23} & & & & & & 47\,s & 2.530 & 2.299 & 2.224 & 2.196 & 6.836 & 7.511 & 5.246 & 7.361 & 222.65 & 0.467 & 0.326 & 0.250 & 0.282 \\
MusiConGen~\cite{DBLP:conf/ismir/LanHCY24} & \checkmark & & \checkmark & & & 47\,s & 2.074 & 1.902 & 1.745 & 1.706 & 7.126 & 7.665 & \textbf{5.771} & 7.309 & 333.84 & 0.680 & 0.211 & 0.104 & 0.536 \\
MuseControlLite~\cite{DBLP:conf/icml/TsaiWLYCCY25} & & & & \checkmark & & 47\,s & 2.604 & 2.354 & 2.253 & 2.256 & 6.943 & 7.585 & 4.826 & 7.549 & 145.91 & 0.292 & 0.368 & 0.246 & 0.279 \\
Stable Audio Control$^*$~\cite{DBLP:conf/icassp/HouLYXSZZ25} & & & & \checkmark & & 47\,s & -- & -- & -- & -- & -- & -- & -- & -- & 158.53 & 0.623 & 0.375 & -- & -- \\
\midrule
\multirow{2}{*}{SAO (ft)} & & & & & & 47\,s & 2.861 & 2.631 & 2.474 & 2.449 & 7.629 & 8.052 & 5.390 & 7.972 & 95.03 & 0.492 & 0.392 & 0.235 & 0.285 \\
 & & & & & & 120\,s & 2.971 & 2.726 & 2.593 & 2.545 & 7.571 & 8.037 & 5.321 & 7.983 & \textbf{89.95} & 0.377 & 0.354 & 0.232 & 0.278 \\
\addlinespace[1pt]
\multirow{2}{*}{ACE-Step 1.5~\cite{DBLP:journals/corr/abs-2602-00744}} & \checkmark & \checkmark & & & & 47\,s & 3.192 & 3.006 & 2.925 & 2.837 & 7.419 & 8.041 & 5.000 & 7.946 & 266.29 & 0.686 & 0.329 & 0.031 & 0.366 \\
 & & & & & & 120\,s & 3.311 & 3.079 & 3.062 & 2.919 & 7.407 & 8.062 & 4.914 & 8.036 & 186.44 & 0.407 & 0.336 & 0.203 & 0.328 \\
\addlinespace[1pt]
\multirow{2}{*}{MuseGran-Qo} & \checkmark & \checkmark & & & & 47\,s & 3.237 & 3.059 & 2.950 & 2.856 & \textbf{7.643} & \textbf{8.189} & 4.632 & 8.195 & 120.46 & 0.496 & 0.382 & \textbf{0.254} & 0.779 \\
 & & & & & & 120\,s & \textbf{3.407} & \textbf{3.194} & \textbf{3.105} & \textbf{2.996} & 7.620 & \textbf{8.189} & 4.647 & \textbf{8.204} & 128.86 & 0.396 & 0.359 & 0.251 & 0.764 \\
\addlinespace[1pt]
\multirow{2}{*}{MuseGran-Co} & \checkmark & \checkmark & & & \checkmark & 47\,s & 3.220 & 3.071 & 2.986 & 2.828 & 7.516 & 8.064 & 4.576 & 8.022 & 104.18 & 0.495 & 0.364 & 0.168 & \textbf{0.786} \\
 & & & & & & 120\,s & 3.341 & 3.117 & 3.061 & 2.911 & 7.572 & 8.085 & 4.700 & 8.086 & 103.10 & \textbf{0.275} & 0.357 & 0.252 & 0.780 \\
\bottomrule
\end{tabular}
\end{table*}

\begin{table}[t]
\centering
\scriptsize
\setlength{\abovecaptionskip}{2pt}
\setlength{\belowcaptionskip}{-2pt}
\caption{Control adherence. Baseline segment metrics: reference values.}
\label{tab:control}
\setlength{\tabcolsep}{2.5pt}
\renewcommand{\arraystretch}{0.80}
\begin{tabular}{@{}l c cc cccc@{}}
\toprule
 & & \textbf{Temp.} & \textbf{Global} & \multicolumn{4}{c}{\textbf{Segment-level}} \\
\cmidrule(lr){3-3} \cmidrule(lr){4-4} \cmidrule(lr){5-8}
 & Dur. & BF1$\uparrow$ & Key$\uparrow$ & CLAP$_s$$\uparrow$ & MuLan$_s$$\uparrow$ & RMS$_a$$\uparrow$ & RMS$_\rho$$\uparrow$ \\
\midrule
SAO (ft) & 120\,s & 0.278 & 0.092 & 0.318 & 0.129 & 0.264 & 0.216 \\
ACE-Step 1.5 & 120\,s & 0.328 & 0.725 & 0.318 & 0.133 & 0.280 & 0.307 \\
MuseGran-Qo & 120\,s & 0.764 & \textbf{0.995} & 0.360 & 0.198 & 0.247 & 0.333 \\
MuseGran-Co & 120\,s & \textbf{0.780} & 0.986 & \textbf{0.382} & \textbf{0.282} & \textbf{0.435} & \textbf{0.711} \\
\bottomrule
\end{tabular}
\end{table}

\subsection{SegAlign}

Under dense joint conditioning, musicality can degrade (\emph{over-conditioning}); cross-attention alone does not ensure intermediate representations internalize condition semantics. SegAlign addresses both issues with segment-level auxiliary supervision (Fig.~\ref{fig:framework}) by pooling hidden states within each annotated music segment.

For segment $k$ spanning latent frames $[s_k, e_k)$, we mean-pool layer-10 hidden states (selected by comparing layers 6,~8,~10,~12) and project via a 3-layer MLP to $\mathbf{z}_k \in \mathbb{R}^{1024}$. Two complementary cosine-similarity losses are applied:

\textbf{External Alignment (EA)} maximizes similarity between $\mathbf{z}_k$ and a frozen GLAP audio encoder embedding of the ground-truth audio segment, encouraging intermediate states to match the audio content of the corresponding segment.

\textbf{Condition Self-Supervision (CondSS)} aligns $\mathbf{z}_k$ with the input condition embedding from the Qwen encoder, ensuring that condition semantics propagate into intermediate representations rather than being diluted by the diffusion objective.

The combined training objective is:
\begin{equation}
\mathcal{L} = \mathcal{L}_{\text{diffusion}} + \lambda(\mathcal{L}_{\text{EA}} + \mathcal{L}_{\text{CondSS}})
\end{equation}
with $\lambda{=}0.3$. SegAlign is applied only during training after main training converges (5 additional epochs, reduced learning rate) to avoid interference during early training when representations are not yet semantically meaningful. At inference, the SegAlign module is discarded and the model operates identically to the base architecture.

\subsection{StructPlanner}
\label{sec:structplanner}

To bridge brief, conversational, or underspecified prompts and the structured specifications required by the conditioning system, we fine-tune Qwen3-14B~\cite{DBLP:journals/corr/abs-2505-09388} via QLoRA~\cite{DBLP:conf/nips/DettmersPHZ23} on 118K prompt--specification pairs. StructPlanner is an interface module rather than a core generative component: it accepts bilingual prompts from keywords to full sentences and normalizes free-form music requests, including colloquial phrasing, into JSON specifications used by MuseGran.

The training pairs are constructed from instrumental music annotations by generating diverse prompts of varying specificity and filtering them for prompt--description consistency. Target specifications convert timestamps to bar counts, discretize segment energy into dynamics labels, and derive meter/BPM from beat annotations for temporal consistency. This enables style, mood, or instrumentation requests to instantiate MuseGran's global, segment-level, and frame-level controls without requiring users to manually provide complete structured specifications. Details, examples, and a quantitative evaluation on 500 prompts (both reach 100\% JSON validity; key validity 100\% vs. 37.4\% for base Qwen3-14B) are provided in the Supplementary Material.

\section{Experiments}

\begin{table}[t]
\centering
\scriptsize
\setlength{\abovecaptionskip}{2pt}
\setlength{\belowcaptionskip}{-2pt}
\caption{Blind subjective evaluation (N=10, 5-point scale). Prompts span multiple styles and durations, up to $\sim$3\,min.}
\label{tab:human}
\setlength{\tabcolsep}{6pt}
\renewcommand{\arraystretch}{0.80}
\begin{tabular}{@{}l cccc@{}}
\toprule
 & \textbf{Coh.}$\uparrow$ & \textbf{Rhy.}$\uparrow$ & \textbf{Str.}$\uparrow$ & \textbf{Overall}$\uparrow$ \\
\midrule
ACE-Step 1.5 & 3.85 & 4.03 & 3.18 & 3.00 \\
SAO (ft) & 3.98 & 3.95 & 3.65 & 3.13 \\
Basic (beat+key) & 3.83 & 3.95 & 3.33 & 3.30 \\
MuseGran-Qo & \textbf{4.53} & \textbf{4.65} & 3.80 & \textbf{4.00} \\
MuseGran-Co & 4.33 & 4.40 & \textbf{4.10} & 3.73 \\
\bottomrule
\end{tabular}
\end{table}

\begin{table*}[t]
\centering
\scriptsize
\setlength{\abovecaptionskip}{2pt}
\setlength{\belowcaptionskip}{-2pt}
\caption{Progressive ablation. MRoPE suffix = bases (in k) for bar/beat/seq: asc 2/5/10 (adopted); mix 10/2/5; dec 10/5/2; uni = all-10k. ``pbp$N$'': periodic bar prior, period $N$; +RoPE-pbp8: standard RoPE. Fixed-window: REPA-style pooling with EA+CondSS; +Seg (equal budget): 5 extra epochs without alignment losses. SAO (ft) segment metrics: reference values.}
\label{tab:ablation}
\setlength{\tabcolsep}{3pt}
\renewcommand{\arraystretch}{0.80}
\begin{tabular}{@{}l cc cc cc cc c c cccc@{}}
\toprule
 & \multicolumn{2}{c}{\textbf{Perceptual}} & \multicolumn{2}{c}{\textbf{Aesthetic}} & \multicolumn{2}{c}{\textbf{Distributional}} & \multicolumn{2}{c}{\textbf{Text-Audio}} & \textbf{Temporal} & \textbf{Global} & \multicolumn{4}{c}{\textbf{Segment-level}} \\
\cmidrule(lr){2-3} \cmidrule(lr){4-5} \cmidrule(lr){6-7} \cmidrule(lr){8-9} \cmidrule(lr){10-10} \cmidrule(lr){11-11} \cmidrule(lr){12-15}
 & Coh$\uparrow$ & Mus$\uparrow$ & PC$\uparrow$ & PQ$\uparrow$ & FAD$\downarrow$ & KL$\downarrow$ & CLAP$\uparrow$ & MuLan$\uparrow$ & BF1$\uparrow$ & Key$\uparrow$ & CLAP$_s$$\uparrow$ & MuLan$_s$$\uparrow$ & RMS$_a$$\uparrow$ & RMS$_\rho$$\uparrow$ \\
\midrule
SAO (ft) & 2.971 & 2.726 & \textbf{5.321} & 7.983 & \textbf{89.95} & 0.377 & 0.354 & 0.232 & 0.278 & 0.092 & 0.318 & 0.129 & 0.264 & 0.216 \\
\midrule
Basic (beat+key) & 3.327 & 3.147 & 4.898 & \textbf{8.358} & 169.23 & 0.484 & 0.360 & 0.215 & \textbf{0.846} & 0.986 & 0.318 & 0.161 & 0.245 & 0.306 \\
\midrule
+MRoPE-asc & 3.356 & 3.154 & 4.934 & 8.230 & 124.61 & 0.387 & 0.338 & 0.213 & 0.739 & 0.980 & 0.345 & 0.169 & 0.261 & 0.342 \\
+MRoPE-mix & 3.346 & 3.147 & 4.751 & 8.244 & 122.23 & 0.436 & \textbf{0.361} & 0.219 & 0.745 & 0.964 & 0.345 & 0.175 & 0.268 & 0.282 \\
+MRoPE-dec & 3.394 & 3.163 & 4.936 & 8.276 & 109.01 & 0.390 & \textbf{0.361} & 0.244 & 0.739 & 0.986 & 0.343 & 0.188 & 0.219 & 0.309 \\
\addlinespace[0.5pt]
+MRoPE-asc-pbp4 & 3.263 & 3.090 & 4.485 & 8.231 & 223.46 & 0.497 & 0.311 & 0.202 & 0.749 & 0.981 & 0.344 & 0.163 & 0.292 & 0.333 \\
+MRoPE-asc-pbp8 & \textbf{3.407} & \textbf{3.194} & 4.647 & 8.204 & 128.86 & 0.396 & 0.359 & 0.251 & 0.764 & \textbf{0.995} & 0.360 & 0.198 & 0.247 & 0.333 \\
\addlinespace[0.5pt]
+MRoPE-uni & 3.344 & 3.100 & 4.830 & 8.065 & 112.67 & 0.284 & 0.357 & 0.250 & 0.794 & 0.983 & 0.327 & 0.190 & 0.244 & 0.347 \\
+RoPE-pbp8 & 3.272 & 3.002 & 5.028 & 8.199 & 122.42 & 0.384 & 0.360 & 0.242 & 0.761 & 0.981 & 0.360 & 0.191 & 0.268 & 0.347 \\
\midrule
+Seg & 3.279 & 3.030 & 5.018 & 8.026 & 107.39 & 0.279 & 0.358 & 0.245 & 0.766 & \textbf{0.995} & 0.366 & 0.258 & \textbf{0.465} & 0.710 \\
\midrule
+Seg (equal budget) & 3.271 & 3.012 & 4.947 & 7.904 & 96.72 & 0.407 & 0.317 & 0.245 & 0.722 & 0.981 & 0.346 & 0.257 & 0.425 & 0.712 \\
+SegAlign (EA: GLAP) & 3.318 & 3.071 & 4.876 & 8.028 & 110.20 & 0.285 & 0.351 & 0.250 & 0.758 & 0.986 & 0.370 & 0.268 & 0.453 & 0.710 \\
+SegAlign (EA: MERT) & 3.297 & 3.049 & 4.989 & 8.011 & 95.02 & 0.277 & 0.350 & 0.239 & 0.775 & 0.988 & 0.370 & 0.250 & 0.417 & \textbf{0.715} \\
\addlinespace[0.5pt]
+SegAlign (CondSS) & 3.229 & 2.955 & 5.119 & 7.969 & 99.08 & \textbf{0.256} & 0.359 & \textbf{0.264} & 0.760 & 0.971 & 0.353 & 0.279 & 0.422 & 0.692 \\
+SegAlign (fixed-window) & 3.401 & 3.141 & 4.843 & 8.056 & 191.43 & 0.280 & 0.307 & 0.209 & 0.744 & 0.984 & 0.359 & 0.267 & 0.445 & 0.687 \\
\addlinespace[0.5pt]
+SegAlign (EA+CondSS) & 3.341 & 3.117 & 4.700 & 8.086 & 103.10 & 0.275 & 0.357 & 0.252 & 0.780 & 0.986 & \textbf{0.382} & \textbf{0.282} & 0.435 & 0.711 \\
\bottomrule
\end{tabular}
\end{table*}

\begin{table*}[t]
\centering
\scriptsize
\setlength{\abovecaptionskip}{2pt}
\setlength{\belowcaptionskip}{-2pt}
\caption{Segment conditioning design ablation. Global/Segment: text encoders; Inject: segment-text injection.}
\label{tab:cond_ablation}
\setlength{\tabcolsep}{2.5pt}
\renewcommand{\arraystretch}{0.80}
\begin{tabular}{@{}lll cc cc cc cc c c cccc@{}}
\toprule
\multirow{2}{*}{Global} & \multirow{2}{*}{Segment} & \multirow{2}{*}{Inject} & \multicolumn{2}{c}{\textbf{Perceptual}} & \multicolumn{2}{c}{\textbf{Aesthetic}} & \multicolumn{2}{c}{\textbf{Distrib.}} & \multicolumn{2}{c}{\textbf{Text-Audio}} & \textbf{Temp.} & \textbf{Global} & \multicolumn{4}{c}{\textbf{Segment-level}} \\
\cmidrule(lr){4-5} \cmidrule(lr){6-7} \cmidrule(lr){8-9} \cmidrule(lr){10-11} \cmidrule(lr){12-12} \cmidrule(lr){13-13} \cmidrule(lr){14-17}
 & & & Coh$\uparrow$ & Mus$\uparrow$ & PC$\uparrow$ & PQ$\uparrow$ & FAD$\downarrow$ & KL$\downarrow$ & CLAP$\uparrow$ & MuLan$\uparrow$ & BF1$\uparrow$ & Key$\uparrow$ & CLAP$_s$$\uparrow$ & MuLan$_s$$\uparrow$ & RMS$_a$$\uparrow$ & RMS$_\rho$$\uparrow$ \\
\midrule
T5 & Qwen & x-attn & 3.266 & 3.012 & 4.867 & 8.094 & 106.59 & 0.305 & 0.357 & 0.239 & 0.719 & 0.985 & 0.364 & 0.251 & 0.413 & \textbf{0.713} \\
T5+GLAP & Qwen & x-attn & 3.279 & \textbf{3.030} & 5.018 & 8.026 & 107.39 & 0.279 & 0.358 & 0.245 & 0.766 & \textbf{0.995} & 0.366 & 0.258 & \textbf{0.465} & 0.710 \\
\addlinespace[0.5pt]
T5+GLAP & Qwen+GLAP & x-attn & \textbf{3.287} & 3.025 & 4.822 & 8.062 & 103.16 & 0.290 & \textbf{0.364} & 0.239 & \textbf{0.776} & 0.988 & 0.369 & 0.250 & 0.440 & 0.712 \\
T5+GLAP & MuQ & x-attn & 3.259 & 3.001 & 4.816 & 7.998 & \textbf{100.77} & 0.265 & 0.358 & \textbf{0.261} & 0.754 & 0.990 & 0.370 & \textbf{0.298} & 0.420 & 0.698 \\
\addlinespace[0.5pt]
T5+GLAP & Qwen & concat & 3.185 & 2.891 & \textbf{5.083} & \textbf{8.123} & 107.54 & \textbf{0.257} & 0.351 & 0.240 & 0.754 & 0.877 & \textbf{0.373} & 0.260 & 0.434 & 0.669 \\
\bottomrule
\end{tabular}
\end{table*}

\subsection{Setup}

\subsubsection{Datasets}
Training uses 213,566 instrumental clips (10,254 hours) from MTG-Jamendo~\cite{bogdanov2019mtg} and an internal collection, with annotations: BPM/key (Essentia~\cite{DBLP:conf/ismir/BogdanovWGGHMRSZS13}), beat/downbeat (BeatNet~\cite{DBLP:conf/ismir/HeydariCD21}), structural segmentation with per-segment RMS (SongFormer~\cite{hao2025songformer}), and text descriptions (MusicFlamingo~\cite{DBLP:journals/corr/abs-2511-10289}). Audio is 44.1\,kHz stereo, max $\sim$180\,s. Evaluation uses Song Describer~\cite{DBLP:journals/corr/abs-2311-10057} non-vocal subset (586 pairs, up to $\sim$120\,s) following stable-audio-metrics\footnote{\url{https://github.com/Stability-AI/stable-audio-metrics}}. Evaluation conditions (beat, key, RMS, and segment boundaries) are extracted from the reference audio with the same estimators as the training annotations.

\subsubsection{Model and Training}
The backbone is a 24-layer DiT with embedding dimension 1536. Audio is encoded into 64-channel latent sequences by a pretrained Oobleck VAE~\cite{DBLP:conf/icassp/EvansPCZTP25} with 2048$\times$ temporal downsampling ($\sim$21.5\,Hz latent rate). Training operates on pre-computed latents ($\sim$4$\times$ speedup vs.\ online encoding) with v-prediction~\cite{DBLP:conf/iclr/SalimansH22}, on 8$\times$ NVIDIA H200 GPUs with effective batch size 192, AdamW~\cite{DBLP:conf/iclr/LoshchilovH19} (lr $5 \times 10^{-5}$, weight decay $10^{-3}$), fp16 mixed precision, and EMA for 20 epochs. SegAlign fine-tunes for 5 additional epochs (lr $2 \times 10^{-5}$, $\lambda=0.3$, supervision at layer 10); the two projection heads (3-layer MLPs, 1536$\to$3072$\to$3072$\to$1024) add only $\sim$35\,M parameters. Inference uses 100-step DPM++ 3M SDE~\cite{DBLP:journals/ijautcomp/LuZBCLZ25} with CFG scale 5.0. Generating $\sim$180\,s takes $\sim$8\,s on a single H200 GPU with 11.4\,GB peak memory. Training uses a fixed seed (42); each evaluation prompt generates a single sample with random initialization, without any selection.

\subsubsection{Evaluation Metrics}
We evaluate along four dimensions: \textbf{Perceptual quality} via SongEval~\cite{yao2025songeval} (Coherence, Musicality, Memorability, Clarity) and AudioBox-Aesthetic~\cite{DBLP:journals/corr/abs-2312-15821} (CE/CU: content enjoyment/usefulness; PC/PQ: production complexity/quality); \textbf{Distributional fidelity} via FAD$_{\text{openl3}}$~\cite{DBLP:conf/interspeech/KilgourZRS19,cramer2019look} and KL$_{\text{passt}}$~\cite{koutini2022efficient}; \textbf{Text-audio alignment} via CLAP~\cite{DBLP:conf/icassp/ElizaldeDIW23} and MuLan~\cite{DBLP:conf/ismir/HuangJLGLE22}; \textbf{Control adherence} via Beat~F1 (70\,ms tolerance), Key accuracy, per-segment CLAP$_s$/MuLan$_s$, RMS$_a$ (RMS-bin accuracy), and RMS$_\rho$ (Spearman correlation of energy contour). Among these, SongEval perceptual scores (Coherence in particular) are considered primary.

\subsection{Objective Evaluation}

\subsubsection{Overall Comparison}
Table~\ref{tab:overall} compares with text-to-music generation (MusicGen-Large~\cite{DBLP:conf/nips/CopetKGRKSAD23}), temporal-control systems (MusiConGen~\cite{DBLP:conf/ismir/LanHCY24}; MuseControlLite~\cite{DBLP:conf/icml/TsaiWLYCCY25}), melody-and-text editing (Stable Audio Control~\cite{DBLP:conf/icassp/HouLYXSZZ25}), the SAO~\cite{DBLP:conf/icassp/EvansPCZTP25} backbone, and ACE-Step~1.5~\cite{DBLP:journals/corr/abs-2602-00744} in instrumental mode. SAO~(ft) denotes SAO fine-tuned on our corpus. Except for Stable Audio Control, models use the same prompts and metric pipeline, each with its supported controls, as annotated in Table~\ref{tab:overall}; these conditions are core capabilities of a control model rather than an unfair advantage.

Three observations emerge. First, adding explicit beat/key conditioning and MusicRoPE substantially improves perceptual scores over SAO~(ft); the quality-oriented variant (MuseGran-Qo) obtains the highest Coherence, improving from 2.971 to 3.407. Second, segment conditioning yields a control-oriented variant (MuseGran-Co) with the lowest 120\,s KL and highest Beat~F1, at a small cost in global text-audio alignment and some perceptual scores relative to the quality-oriented variant, reflecting the difficulty of satisfying multiple controls. Third, our FAD remains higher than SAO~(ft); we hypothesize that explicit beat constraints narrow the output distribution---a known trade-off between controllability and distributional diversity. In our protocol, 120\,s outputs receive higher perceptual scores than 47\,s, likely because longer context exposes phrase development and repeated motifs that shorter segments cannot capture. On an in-house 78-sample 180\,s set, MuseGran-Co holds Coherence 3.41 and BF1 0.79, consistent with 120\,s results.

\subsubsection{Control Adherence}

\begin{figure*}[t]
\centering
\includegraphics[width=1\textwidth]{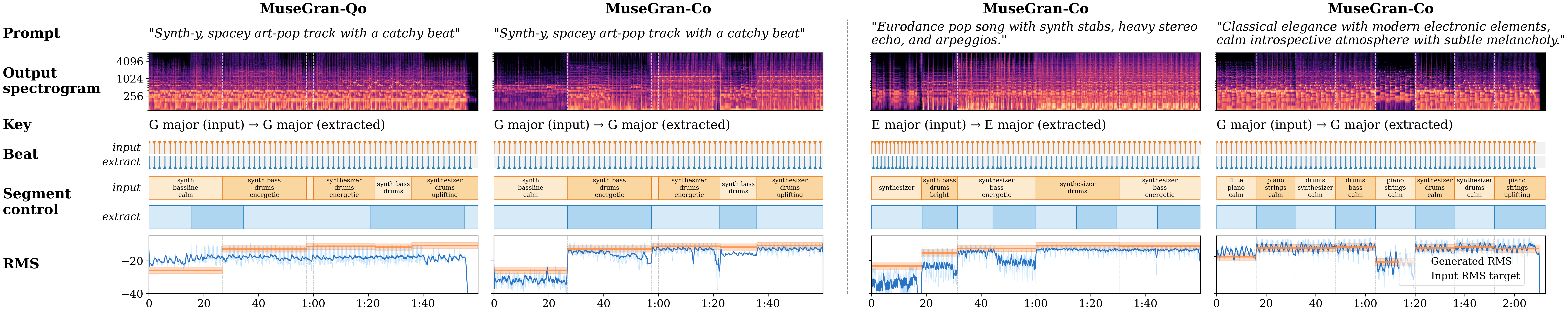}
\vspace{-8mm}
\caption{Multi-granularity control visualization (key, beat/downbeat, segment controls). Left: same-prompt comparison of MusicRoPE-only vs. MuseGran-Co; the latter shows clearer segment-level controllability. Right: two MuseGran-Co examples.}
\label{fig:segment_control}
\end{figure*}

Table~\ref{tab:control} evaluates interface controls: frame-level beat/downbeat, global key, segment text, and segment RMS. SAO~(ft) and ACE-Step~1.5 lack the same segment-level controls, so their segment metrics are reference values, not conditioned adherence scores. MuseGran improves Beat~F1 over SAO~(ft) (0.780 vs. 0.278) and ACE-Step~1.5 (0.780 vs. 0.328), while near-unity Key accuracy confirms tonal control. These gains, together with Table~\ref{tab:cond_ablation}, indicate that beat, key, segment-text, and RMS controls benefit from injection at their corresponding temporal granularities.

Segment metrics show complementary roles for MusicRoPE and segment conditioning. Without segment text/RMS inputs, MusicRoPE improves CLAP$_s$ by 13\% over Basic, consistent with more coherent phrase-level representations. Adding segment conditioning doubles RMS$_\rho$ to 0.711. Decoupling the two segment conditions confirms their complementary roles: RMS-only reaches RMS$_\rho$ 0.672 (MuLan$_s$ 0.154) and text-only yields MuLan$_s$ 0.253 (RMS$_\rho$ 0.171). Fig.~\ref{fig:segment_control} visualizes the resulting control behavior, including global key, frame-level beat, and segment-level dynamics/semantics.

The RMS$_a$--RMS$_\rho$ gap (0.435 vs.\ 0.711) indicates relative contour is captured more reliably than absolute magnitude, as RMS$_a$ penalizes discrete bin mismatches more severely.

\subsection{Subjective Evaluation}

We conduct a blind listening study with 10 raters on 20 prompts spanning multiple styles and durations (45--167\,s, mean 99\,s). Each system is rated on a 5-point scale (Coherence, Rhythm, Structure, Overall). Two findings emerge (Table~\ref{tab:human}). First, MuseGran-Qo beats SAO~(ft) on Coherence (4.53) and Rhythm (4.65) ($p{<}0.05$), confirming its quality-oriented design; notably, beat/key alone (Basic) sounds mechanical, while adding MusicRoPE restores the natural accent and scores above SAO~(ft) subjectively. Second, MuseGran-Co trends higher on Structure than SAO~(ft) and MuseGran-Qo (4.10 vs. 3.65/3.80, n.s.), suggesting that segment control may shape perceived structure. The quality--control trade-off in Tables~\ref{tab:overall} and~\ref{tab:control} is thus an intentional design choice.

\subsection{Ablation Study}
\label{sec:ablation}

We conduct progressive ablations (Table~\ref{tab:ablation}) and design ablations (Table~\ref{tab:cond_ablation}). ``Basic'' augments SAO~(ft) with beat and key conditioning using standard RoPE.

\subsubsection{Effect of MusicRoPE}
The Basic baseline (beat+key with standard RoPE) substantially outperforms SAO~(ft) across perceptual and control metrics, confirming that beat and key conditioning provides the primary structural foundation for long-form gains. Its elevated FAD relative to SAO~(ft) suggests a narrowing of the output distribution under explicit rhythmic constraints, an inherent trade-off in controllable generation.

Adding MusicRoPE improves distributional fidelity while maintaining perceptual quality, suggesting that metrical position information helps guide generation toward more realistic distributions. The tested group arrangements generally improve coherence and distributional metrics over Basic, indicating that the benefit is not limited to a single base assignment. $P{=}8$ improves most metrics over $P{=}4$, aligning with the median 8-bar segment length; $P{=}4$ likely imposes a mismatched periodicity.

MusicRoPE partitions rotation pairs into bar, beat, and sequence groups with differentiated frequencies, where the coarser bar/beat rotations inherently reduce sensitivity to point-wise frame positions. This leads to a BF1 decrease (0.846$\to$0.764) but reflects a beneficial trade-off: relaxing frame-exact beat matching in favor of metrical coherence, as evidenced by improved SongEval perceptual scores. The uniform base (3.344) and standard RoPE with only the periodic prior (3.272, below Basic 3.327) both trail MusicRoPE: the partitioning itself drives the gains.

\subsubsection{Effect of Multi-Granularity Conditioning}
Adding segment conditioning (``+Seg'') more than doubles RMS$_\rho$ and improves MuLan$_s$ by 30\%, while Coherence decreases moderately---an expected trade-off: denser conditioning constrains generative freedom. We view MuseGran-Qo as quality-oriented and MuseGran-Co as control-oriented for applications requiring explicit segment-level dynamics or semantics. Compared with the preceding variant, the segment-conditioned model preserves Beat~F1 and Key accuracy (both $|\Delta|{\le}0.002$), indicating limited interference with other controls.

Table~\ref{tab:cond_ablation} ablates design choices: T5+GLAP provides the highest overall perceptual quality among global text encoders; MuQ~\cite{zhu2025muq} (a self-supervised music representation model pretrained with Mel-RVQ) achieves the lowest FAD among cross-attention variants but lower perceptual quality; concatenation slightly improves CLAP$_s$ but degrades Coherence and Key accuracy, suggesting stronger interference across control granularities. We adopt T5+GLAP (global) with Qwen (segment) via cross-attention for the most favorable quality--control balance.

\subsubsection{Effect of SegAlign}

SegAlign provides targeted gains where dense segment-level requirements otherwise reduce perceptual quality. EA improves Coherence while maintaining RMS$_\rho$, suggesting alignment counteracts part of the over-conditioning without sacrificing contour adherence. GLAP-based EA achieves better MuLan$_s$ than MERT~\cite{DBLP:conf/iclr/LiYZMCYXLRBGDLC24}, while MERT yields lower FAD, suggesting complementary semantic and acoustic strengths; we select GLAP. Adding CondSS further improves KL and MuLan$_s$, consistent with better retention of segment-text information; CondSS alone lifts MuLan$_s$ (0.258$\to$0.279) at a small Coherence cost (3.279$\to$3.229); fixed-window pooling degrades FAD (103$\to$191). The slight RMS$_a$ decrease with stable RMS$_\rho$ shows SegAlign preserves relative energy contours more reliably than absolute magnitudes. Under an equal budget---continuing +Seg for 5 epochs without alignment losses---Coherence/MuLan$_s$ reach only 3.271/0.257 (vs. 3.341/0.282): the gains stem from alignment, not extra epochs.

\subsection{Limitations}

Several limitations remain. First, automated annotation tools (BeatNet, SongFormer, MusicFlamingo) propagate errors into training labels. Second, SegAlign provides moderate improvements via single-layer cosine alignment; preference optimization may yield more substantial recovery. Third, segment-level control is stronger for RMS/dynamic trajectories than for fine-grained textual semantics.

\section{Conclusion}

We have presented MuseGran, a multi-granularity conditioning framework for long-form instrumental music generation that realizes global, segment, and frame-level specifications within a single latent diffusion Transformer. By matching injection pathways to condition granularity, MuseGran supports heterogeneous controls with limited interference while generating 180\,s stereo music.

MusicRoPE introduces metrical hierarchy into self-attention geometry, adding incremental coherence and distributional-fidelity gains on top of explicit beat/key conditioning, while SegAlign mitigates over-conditioning without sacrificing controllability. The StructPlanner interface maps free-form prompts to structured specifications, making multi-granularity control more accessible.


\end{document}